\pdfoutput=1
\documentclass[twocolumn,10pt]{article}

\usepackage[letterpaper,margin=2.25cm]{geometry}
\usepackage[T1]{fontenc}
\usepackage{newtxtext,newtxmath}
\usepackage{amsmath}
\usepackage{graphicx}
\usepackage{booktabs}
\usepackage{makecell}
\usepackage{tabularx}
\usepackage{subcaption}
\usepackage{xcolor}
\usepackage{appendix}
\usepackage{float}
\usepackage{enumitem}
\usepackage{cite}
\usepackage{caption}
\usepackage{url}
\usepackage[colorlinks=false,pdfborder={0 0 0}]{hyperref}
\usepackage{balance}

\providecommand{\orcidlink}[1]{}
\providecommand{\authormail}[1]{\href{mailto:#1}{#1}}
\makeatletter
\@ifundefined{remark}{%
  \newcounter{remarkctr}%
    {\par\medskip}%
  \@addtoreset{remarkctr}{section}%
}{}
\makeatother
\providecommand{\listheading}[1]{\noindent\textbf{#1}\par\smallskip}

\usepackage{amssymb,amsfonts}
\usepackage{microtype}
\usepackage{xurl}
\usepackage{cuted}
\begin{document}

\twocolumn[{%
\begin{center}
{\large\bfseries Space Dart, a Delta-Wing Stratospheric Glider, for Entertainment, Education and Scientific Research\par}
\vskip 0.93em
{\normalsize
\textbf{Jacopo Sartori}\textsuperscript{a,*},\ \textbf{Francesco Ghinamo}\textsuperscript{a},\ \textbf{Marco Adam Tesi}\textsuperscript{a},\ \textbf{Angelo Lerro}\textsuperscript{a},\ \textbf{Alberto Congedi}\textsuperscript{b},\ \textbf{Luca Simonini}\textsuperscript{b},\ \textbf{Omer Burak Iskender}\textsuperscript{c}\par}
\vskip 0.93em
{\normalsize\textsuperscript{a}\,\textit{Politecnico di Torino, Turin, Italy. {E-mail:~\authormail{s326558@studenti.polito.it}, \authormail{francesco.ghinamo@polito.it}, \authormail{s331991@studenti.polito.it}, \authormail{angelo.lerro@polito.it}}}\par}
\vskip 0.31em
{\normalsize\textsuperscript{b}\,\textit{Thales Alenia Space, Italy. {E-mail:~\authormail{alberto.congedi@thalesaleniaspace.com}, \authormail{luca.simonini@thalesaleniaspace.com}}}\par}
\vskip 0.31em
{\normalsize\textsuperscript{c}\,\textit{Final Proximity Space Systems, T\"{u}rkiye. {E-mail:~\authormail{burak@finalproximity.com}}}\par}
\vskip 0.31em
{\normalsize\textsuperscript{*}\,Corresponding author\par}
\vskip 0.62em
\noindent\rule{\linewidth}{0.4pt}
\vskip 0.25em
{\small\itshape \textbf{Accepted for publication.} 77th International Astronautical Congress (IAC 2026), Antalya, T\"{u}rkiye, 5--9 October 2026; paper IAC-26,B5,IP,3,x112748. This is the accepted version (the authors' preprint) and not the version of record.\par}
\vskip 0.25em
\noindent\rule{\linewidth}{0.4pt}
\end{center}
\vskip 0.62em
\begin{center}
\textbf{Abstract}
\end{center}
\noindent
The growing demand for low-cost platforms capable of operating in the stratosphere and upper atmosphere has driven increasing interest in unconventional aerial vehicles. Balloon-launched gliders offer a promising approach, exploiting the high-altitude capabilities of scientific probes while providing the controlled, sustained flight of unpowered aerodynamic vehicles. The latter also represents a viable solution for the development of a new-concept gaming platform. However, few platforms have been designed to serve both gamified and scientific purposes. This paper presents Space Dart, a delta-wing glider capable of being launched from a stratospheric balloon, originally conceived for gamified missions and subsequently evolved into a versatile multi-mission platform. The work presents the flight characteristics of Space Dart and discusses its performance across both recreational and scientific mission profiles. The flexibility of the platform is also explored: the onboard systems configuration can be adapted to suit specific mission objectives, and the vehicle's dimensions can be scaled to accommodate more complex payloads while keeping the underlying structural architecture unchanged. Furthermore, Space Dart's design shows significant adaptability for scientific applications. Its RF-transparent structure makes it particularly well suited for electromagnetic monitoring, with further potential applications spanning atmospheric sampling, GNSS-based studies, and altimetric measurements. Each scenario primarily requires a reconfiguration of the onboard payload, leaving the vehicle's structure substantially unchanged. The paper concludes by outlining a roadmap for Space Dart's evolution towards a modular and standardized stratospheric platform, offering a flexible and cost-effective solution for a broad range of scientific, technological, and outreach missions.
\vskip 1.55ex
}]
\begin{strip}
\noindent
\noindent\begin{minipage}[t]{0.53\textwidth}
\listheading{Acronyms}
\normalsize\renewcommand{\arraystretch}{0.70}
\begin{tabularx}{\linewidth}{@{}lX@{}}
\textbf{A2RL} & Abu Dhabi Autonomous Racing League \\
\textbf{CAD} & Computer-Aided Design \\
\textbf{ESA} & European Space Agency \\
\textbf{ESTEC} & European Space Research and Technology Centre \\
\textbf{GNSS} & Global Navigation Satellite System \\
\textbf{NASA} & National Aeronautics and Space Administration \\
\textbf{RANS} & Reynolds-Averaged Navier--Stokes \\
\textbf{SAE} & Society of Automotive Engineers \\
\textbf{STEAM} & Science, Technology, Engineering, Arts and Mathematics \\
\textbf{UNESCO} & United Nations Educational, Scientific and Cultural Organization \\
\end{tabularx}
\end{minipage}\hfill
\begin{minipage}[t]{0.43\textwidth}
\listheading{Abbreviations}
\normalsize\renewcommand{\arraystretch}{0.70}
\begin{tabularx}{\linewidth}{@{}lX@{}}
\textbf{AR} & Augmented Reality \\
\textbf{CFD} & Computational Fluid Dynamics \\
\textbf{FCS} & Flight Control System \\
\textbf{FPV} & First-Person View \\
\textbf{HDR} & High Dynamic Range \\
\textbf{HTTP} & Hypertext Transfer Protocol \\
\textbf{HUD} & Heads-Up Display \\
\textbf{IAC} & International Astronautical Congress \\
\textbf{LRS} & Long-Range System \\
\textbf{OSD} & On-Screen Display \\
\textbf{UAV} & Unmanned Aerial Vehicle \\
\end{tabularx}
\end{minipage}
\end{strip}

\clearpage

\section{Introduction}

\subsection{Context}

The Space Dart project is conceived within the SpArks intrapreneurial project in the frame of Thales Alenia Space's industrial accelerator Space Business Catalyst. The SpArks project, an open innovation initiative, was conceived from the broad theme of Life in Space; it aimed at developing public, personal utilisation of space as centerpoint of any Space Economy and seed of any Life in Space opportunity, complementing the current model of private capital ventures, governmental initiatives and military applications. Space Dart is the starting point of public participation in aerospace: the same object that carries scientific instruments to the stratosphere can also be a shared experience accessible to anyone through a screen.

\subsection{Purpose and Scope}

This paper presents the Space Dart, a stratospheric delta glider developed through three Master theses in collaboration with Politecnico di Torino (F. Ghinamo, 2025 \cite{ghinamo2025}; M. A. Tesi, 2026 \cite{tesi2026}; J. Sartori, 2026 \cite{sartori2026}), constituting together a complete development cycle from concept to flight.

The Space Dart is conceived as a game element: a physical vehicle carried to altitude by a meteorological balloon, under the simple regulatory framework for unmanned free balloons, and released for an unpowered glide back to Earth, navigable in real time through an augmented reality interface pilotable from remote and with the flight accessible to any participant with a screen.

After this brief introduction, the paper explores the gamification and its utilisation in outreach of Space initiatives, then dive into the definition of the physical properties of the device, its characteristics and configuration and the first flight test results. It progresses into the exploration of the Space Dart flight simulator, a validation tool for the vehicle's flight control laws, the engine of the interactive demonstration presented at IAC 2026, and a demonstration of the entire concept. It finally explores the potential use cases and concludes with the status, the lessons learned and the way forward.

\section{Gamification and Space Outreach}

For most of the history of spaceflight, public engagement with space followed a single model: observation. People watched launches, read mission reports, and followed the careers of astronauts. The boundary between those who do space and those who watch space was insurmountable. That boundary is eroding. The convergence of three trends, the democratisation of access to aerospace hardware, the maturation of interactive digital media, and the emergence of participatory platforms at global scale, is creating conditions in which space can be experienced rather than merely observed.

\subsection{The Spectrum from Simulation to Participation}

Public engagement with space is defined by two dimensions: the degree of physical reality involved, and the degree of individual participation. At one extreme sits passive observation with no possibility of influence. At the other sits direct participation in a real mission, as a scientist, engineer, or operator. Between these extremes, a new middle territory has opened, illustrated by five categories of experience.

Simulation was the first step into that middle territory. Games like Kerbal Space Program \cite{squad2011}, first released in 2011, demonstrated that orbital mechanics and rocket engineering could be taught effectively through play. NASA formalised a partnership with the game's developer, Squad, creating a mission pack based on the Asteroid Redirect Mission \cite{maiberg2014}. In February 2023, ESA launched Kerbal Space Program 2 from its ESTEC research and technology centre in the Netherlands because, as ESA's Head of Communication Philippe Willekens stated, "the ability of games and gaming to really engage and involve people is wonderful. It allows everyone to experience the challenges and excitement of real space exploration for themselves." \cite{esaKsp2023}. The game does not connect players to real missions; but it creates genuine understanding of real physics, and genuine motivation to pursue real careers. Multiple other games are currently used for the same purpose, worth citing open world games as Minecraft \cite{nasaMicrosoft2023,nasaMinecraft2023} and Fortnite \cite{esaFortnite2024}.

Citizen science extended the model from simulation to direct scientific contribution. Platforms like Zooniverse \cite{zooniverse2026} enlist distributed public effort in tasks that would be prohibitively expensive if delegated to professionals alone. ESA's Euclid Galaxy Zoo project \cite{euclid2024}, launched in 2024, invites anyone to classify galaxy shapes from space telescope imagery, contributing directly to the scientific analysis of a flagship mission. The contribution is real; the barrier to entry is a browser and twenty minutes.

New athletic disciplines demonstrated that physical vehicles, operated remotely and streamed live, could generate the audience dynamics of professional sport. The Drone Racing League, founded in 2015, reached 250 million households across more than 140 markets by 2022 \cite{lore2022}, broadcast on thirteen sports networks across six continents. The global FPV racing drone market reached USD 850 million in 2025, projected to grow at 12.8\% annually through 2034 \cite{dataintelo2024}. Abu Dhabi elevated this principle to institutional investment: ASPIRE's Abu Dhabi Autonomous Racing League (A2RL) \cite{aspire2023}, inaugurated in 2024 at the Yas Marina Circuit with autonomous Formula cars on a Dallara Super Formula chassis, extended into autonomous drone racing in April 2025 where, for the first time in a formal competition, an AI-piloted drone defeated a world champion human FPV pilot, before 2,500 spectators and with a USD 1 million prize pool \cite{tii2025}. What unites all these developments is not the specific vehicle but the underlying structure: physical stakes, global streaming, and a competitive format legible to audiences with no technical background.

Direct presence as a service took its first concrete steps in most recent years. Sen, a London-based space media company founded in 2014 by Charles Black, installed, in 2024, its SpaceTV-1 camera system on the International Space Station, the world's first commercial 4K livestream from orbit \cite{sen2025}, freely accessible on sen.com, YouTube, and mobile apps for over twenty hours per day. Sen's stated mission is to deliver the "overview effect", the transformation of perception that astronauts describe upon first seeing Earth from space, to anyone with a screen . The stream is not a recording, a highlight reel, or a curated product: it is Earth, live, from 400 kilometres altitude, available continuously to anyone who looks for it.

Personal participation in a real mission reached a new milestone on 14 January 2025, when SAT GUS lifted off aboard SpaceX Falcon 9 Transporter-12 from Vandenberg Space Force Base. SAT GUS is a 12U CubeSat designed and built by Tyvak International in Turin, Italy in partnership with Mark Rober, former NASA Curiosity rover engineer and YouTube creator with tens of millions of subscribers \cite{satgus2025}. The satellite carries a Redwire HDR camera system and a Google Pixel smartphone; any person can upload a photograph to spaceselfie.com, have it displayed on the satellite screen and photographed against the curvature of Earth, and receive the image back on Earth \cite{weston2025}. The project cost USD 5 million and three years of development. SAT GUS is not a gimmick, it is a satellite built by a professional aerospace company, integrated with flight-proven imaging technology, and operated as a STEAM outreach mission.

Each of these developments addresses part of the problem. Simulation provides understanding but no stakes. Citizen science provides contribution but no direct experience of the physical domain. Competitive aerial sports provide physical stakes and spectacle but are bounded by the visual range and regulatory envelope of low-altitude flight.

\subsection{Space Dart as a Framework for the Playable Frontier}

The Space Dart concept, a stratospheric glider, released from a meteorological balloon and navigated back to Earth through a real-terrain augmented reality interface, is precisely the missing step. It is physically real, publicly accessible, and it is scalable. The same event that involves one pilot at the controls can simultaneously involve thousands of spectators navigating the same flight in the simulator, participating in the collective experience of bringing a real vehicle home from the edge of space.

In addition the stratosphere is sufficiently close to Earth to be inexpensive to access, but also where the curvature of the Earth becomes visible, where the atmosphere thins to a fraction of its sea-level density, where the silence and scale of near-space are palpable. It is the domain from which no publicly accessible experience has yet been built.

The framework has three layers. The physical layer is the vehicle itself: a sub-kilogram delta glider carried to the stratosphere by a meteorological balloon and released for an unpowered glide. The consequences are real; the atmospheric physics are unmediated. The interface layer is the simulator: a real-terrain, browser-based environment in which the same flight can be experienced, navigated, and scored by participants anywhere in the world. The competition layer is the event structure: multiple teams, a shared airspace, a scoring system legible to a streaming audience, and a pilot class that, like FPV racing or Formula 1, is elite enough to reward expertise but accessible enough to build a broad following.

The progression from observation to participation does not require building a rocket, but just a vehicle small enough to be inexpensive, a mission profile consequential enough to be dramatic, an interface accessible enough to be inclusive, and a competition structure compelling enough to sustain attention.

\section{Space Dart}

\subsection{Introduction}

Coming to consider more technical aspects about the Space Dart, the following paragraphs provide details about the work carried out in the three theses mentioned in 1.2. The preliminary design study is carried out in the first manuscript, which explores and defines the main baseline requirements, deducing the technical constraints insisting on the final product. This lays the basis for the preliminary design of the aircraft.

First, avionic system analysis is carried out: after defining the devices needed, the overall system architecture is studied. Furthermore, particular attention is dedicated to aircraft configuration definition and preliminary aeromechanical evaluations. Being this an overall design of the glider, only approximate analysis models are employed. Basic structural evaluations are performed as well to validate the applicability of the design also from a stress and strain standpoint.

The activities conducted within the framework of this work are aimed at providing a preliminary platform definition on which further detailed analysis can be undertaken.

The second thesis focuses on the aerodynamic characterization and stability evaluation of the Space Dart configuration. It develops a complete aerodynamic database, relying on the preliminary design, through a combined use of potential-flow methods and high-fidelity CFD. The objective is the definition of an aerodynamic database, characterizing flight performance, static stability and dynamic stability. Also a precise evaluation of the aerodynamic polar curves is conducted. The work iteratively refines the glider geometry across multiple configurations, evaluates stability derivatives and polar curves, and validates them through RANS-based simulations at both sea-level and stratospheric conditions. Particular attention is dedicated to control-surface sizing, dynamic modes and equilibrium conditions, ensuring the vehicle meets stability requirements while fitting the expected performance features. This process leads to a final, flight-ready configuration and provides the aerodynamic foundation required for subsequent experimental campaigns and flight-test planning.

Regarding model assembly and test activities, the third manuscript addresses the most practical aspects of the project. The Space Dart geometry is reconstructed in a CAD environment, defining every detail of interest for subsequent manufacturing and avionic integration. Compromises among building material, actuators integration and connection to moving surfaces, weight and balance constraints are taken into account to this end.

The airframe is then produced via high-precision 3D printing. After completing the build, a dedicated flight-test plan is defined, including release conditions and data-acquisition strategies. The prototype is finally validated through a series of experimental campaigns, during which the glider is launched using a radio-controlled helicopter acting as an airborne launch platform. These tests provide essential insight into real-flight behaviors and constitute the first experimental verification of the Space Dart concept.

\subsection{Functional Chains}

The following chapter showcases the main technical aspects of the Space Dart: an initial discussion of the baseline requirements is presented, followed by a presentation of the overall design, both from an avionic perspective and from aircraft configuration standpoint.

\subsubsection{Requirements Analysis}

The first step that is performed at the beginning of any project is requirement definition and so has been done for the Space Dart. Four major sources of requirements are considered for this design: regulatory constraints, environmental conditions, mission objectives, and aerodynamic considerations. The requirements considered are aimed at defining the operational envelope, performance and operability criteria the final system must satisfy.

From a regulatory standpoint, the glider is subjected to the European Union legislation about balloon-borne operations, as it is intended to be released from a stratospheric balloon. This introduces limitations on its physical characteristics and operational behavior. The vehicle must remain within a maximum wingspan of 0.80 m and a maximum mass of 1 kg, ensuring compatibility with the selected carrier. Furthermore, the regulatory environment requires that the glider be capable of determining its geographical position throughout the flight, maintaining reliable communication with ground operators.

Environmental requirements are directly related to the mission profile this aircraft is designed for. The Space Dart is capable of operating across both the cold, thin stratosphere and the warmer and denser troposphere. The stratospheric segment of the mission exposes the vehicle to extremely low air density, reduced dynamic pressure, and low Reynolds numbers, conditions that significantly influence aerodynamic behavior and stability. Temperature gradients, variations in the speed of sound further shape the aerodynamic and structural requirements. This poses a considerably strict requirement on the maximum Mach number the aircraft can fly at. The threshold is set to 0.3, the limit of incompressible flow. This enables the usage of linearized models to assess preliminary aerodynamic features of the aircraft. As the vehicle descends into the troposphere, it encounters denser air, higher dynamic pressures demanding robustness across a wide range of atmospheric conditions. The glider must therefore maintain controllability, stability, and predictable aerodynamic performance throughout the entire descent profile.

Mission-driven requirements define the functional objectives of the Space Dart. The vehicle must be capable of executing a controlled glide from high altitude, following a predefined trajectory, and reaching a designated landing area. This includes the ability to maintain stable equilibrium conditions, respond effectively to control inputs, and counteract external disturbances such as wind or lateral gusts. The mission also requires continuous transmission of telemetry and visual data to the ground, ensuring real-time monitoring of the flight. Additionally, the glider must be capable of performing specific maneuvers during testing campaigns, enabling the evaluation of its dynamic stability characteristics.

Aerodynamic requirements constitute a substantial portion of the design constraints. The vehicle must feature static stability in both longitudinal and lateral-directional axes. Aerodynamic derivatives must ensure sufficiently controllable behavior while still taking advantage of the highly maneuverable delta-wing layout and well tolerance of high angle of attack flight attitudes. Dynamic stability requirements include the presence of adequately damped modes, ensuring that oscillatory responses decay over time without compromising controllability. The aerodynamic surfaces must provide sufficient authority for pitch, roll, and yaw control, enabling coordinated flight and compensation for environmental disturbances. Finally, the glider must satisfy equilibrium conditions at both sea-level and stratospheric altitudes, ensuring that its aerodynamic characteristics remain consistent with the mission profile.

\subsubsection{Avionics System}

The onboard avionics system is conceived as a centralized, compact assembly of sensing, communication and control devices. Its objective is to satisfy the operational, regulatory and mission-driven requirements identified during the preliminary design phase. Several requirements directly impose the presence of specific subsystems: the regulatory framework demands continuous geographical positioning, motivating the inclusion of a GNSS module; the need for stable and low-latency communication with ground operators requires a robust radio-frequency link, which is realized using an ExpressLRS equipment; the mission profile, which includes controlled glide, trajectory tracking and coordinated maneuvers, necessitates an onboard real-time flight controller capable of interpreting sensor data and generating appropriate control actions. This further justifies the presence of inertial and airspeed sensing devices to ensure reliable attitude and speed estimation across the entire flight envelope.

The avionics suite includes several key components. The flight controller acts as the computational core of the system, implementing stabilization algorithms, sensor data integration and actuators command generation. It interfaces with an inertial measurement unit providing accelerometer and gyroscope data, essential for attitude determination and pitch, yaw and roll rate sensing. A barometric sensor contributes to altitude estimation. The GNSS receiver ensures continuous position tracking, fulfilling both regulatory requirements and mission needs for trajectory monitoring. An airspeed sensor provides dynamic pressure information, enabling more accurate control in varying atmospheric conditions. Communication with the ground is ensured through a long-range radio transceiver, selected to guarantee low latency and high reliability even at significant distances. An analog video transmission module and onboard camera enable real-time visual feedback, supporting both mission monitoring and the edutainment objectives of the SpArks initiative. Together, these devices allow the glider to maintain stable flight, follow predefined paths, transmit telemetry, and respond to operator inputs with precision.

The definition of the above described avionics architecture required a dedicated trade-off analysis between two initial configurations: a centralized functionality solution and a distributed functionality solution. In the centralized approach, a single core unit manages all sensing, processing and communication tasks, acting as the central node of the architecture. This option was ultimately selected, as it significantly simplifies integration, reduces wiring complexity in favor of the coherence of the onboard data flow. This layout also facilitates advanced functionalities such as generating a unified video stream with telemetry overlaid through an On-Screen Display (OSD), a feature that would have required more complex synchronization in a distributed setup. Conversely, the distributed architecture offered advantages in modularity and redundancy, while introducing difficulties in assemblies' integration, since it would have required bus-like architecture. The relatively contained number of avionic devices wouldn't justify the need for it. The centralized architecture, instead, adopts a "star" topology, in which the onboard computer acts as the hub to which all other devices---sensors, communication modules and peripheral units---are directly connected, ensuring streamlined integration and efficient system management.

Overall, the avionics system provides the essential capabilities required for controlled descent, real-time monitoring and safe operation, forming the technological backbone of the Space Dart's mission profile.

\subsubsection{Aircraft Configuration}

The final configuration of the Space Dart glider converged into a streamlined and compact aerodynamic layout characterized by a tailless delta-wing planform complemented by a single vertical stabilizer. This configuration, refined through successive design iterations and validated in the aerodynamic detailed study, reflects the need for a vehicle capable of maintaining stable and controllable flight across a wide range of atmospheric conditions. The delta wing serves as the primary lifting surface, characterized by a pronounced sweep angle, low aspect ratio, and a broad root chord. These geometric features contribute to inherent longitudinal stability and provide favorable aircraft behaviour. The wing's continuous surface, free of a horizontal tail, integrates both lifting and control functions, forming the aerodynamic core of the vehicle.

Control authority is provided by a pair of elevons located along the trailing edge of the wing. These combined control surfaces enable simultaneous pitch and roll modulation, allowing the glider to maintain equilibrium, respond to pilot inputs, and execute coordinated maneuvers. Their placement and sizing were progressively optimized throughout the design process.

The single vertical tail is mounted on the aft part of the fuselage and is sized to generate the necessary yawing moment to counteract sideslip. The rudder integrated into this surface provides additional directional control, supporting coordinated turns and compensating for lateral disturbances.

The above-reported details about the aerodynamic layout describe the overall general architecture of the aircraft and briefly introduce the reasons that led to this design. The following section further explores in more detail the aerodynamic modeling and study of the Space Dart.

\subsection{Aerodynamic Modelling}

The aerodynamic characterization of the SpaceDart stratospheric glider was carried out through an iterative, two-tier methodology combining low-order potential-flow analysis with high-fidelity CFD validation. This approach allowed rapid screening of candidate geometries while ensuring that the final configuration was validated under viscous, Reynolds-representative conditions.

\subsubsection{Preliminary Analysis with Potential-Flow Methods}

Each candidate geometry was analyzed using a combined vortex-lattice and panel method approach available in OpenVSP\footnote{\textbf{OpenVSP website:} \url{https://openvsp.org/}}: the lattice method was applied to the thin lifting surfaces (wing, vertical tail, control surfaces), while the panel method captured the bluff-body effects of the fuselage, avoiding the need for empirical corrections to account for its contribution \cite{tesi2026}. This coupled formulation provided the basis for identifying stability shortcomings and driving the subsequent geometry revisions.

For each candidate configuration, aerodynamic polars were computed across a representative range of angles of attack at sea-level conditions. A dedicated routine then solved the longitudinal trim equations to obtain the equilibrium flight condition. Static and control-surface stability derivatives were extracted at the trim condition and fed into a linearized model to characterize the aircraft's dynamic modes and verify their stability. Only configurations meeting the static and dynamic stability requirements advanced to CFD validation.

\subsubsection{CFD Validation}

Stability derivatives predicted by OpenVSP at trim were validated through steady RANS simulations in STAR-CCM+\footnote{\textbf{STAR-CCM+ website:} \url{https://www.siemens.com/it-it/products/simcenter/fluids-thermal-simulation/star-ccm/}} \cite{tesi2026}. The computational domain was designed to allow angle of attack and sideslip to be varied without repositioning the aircraft, with appropriate boundary conditions defined for the inlet, outlet, lateral surfaces, and the vehicle itself.

The volume mesh was refined near the aircraft surface, following a dedicated mesh sensitivity study, and an appropriate turbulence model was used throughout, with a transition model additionally activated for the high-altitude simulations, where the reduced Reynolds number makes laminar-to-turbulent transition significant, while sea-level cases were treated as fully turbulent \cite{tesi2026}.

If CFD-derived stability derivatives confirmed the OpenVSP predictions, the configuration proceeded to full characterization; otherwise the geometry was revised and the loop restarted. The final configuration satisfied all static and dynamic stability requirements at sea level, enabling the final characterization step.

\subsubsection{Final Aerodynamic Database}

The validated final configuration was fully characterized via CFD at two Reynolds numbers representative of the mission profile: one at sea level and one at stratospheric altitude. Full-range polars were computed at both conditions, together with control and stability derivatives and the corresponding trim states.

Results show marked departures from the inviscid OpenVSP predictions: the lift curve exhibits a post-stall plateau typical of delta wings \cite{polhamus1966}, a feature inviscid methods cannot capture, while the pitching-moment curve remains linear only over a limited range of angles of attack. The trim angle of attack dropped considerably compared to the OpenVSP prediction, with a corresponding increase in trim speed and glide angle at both altitudes. Comparing the two Reynolds regimes, the lift-curve slope is comparable, while the maximum lift coefficient is slightly lower at the lower Reynolds number. Drag increases at the lower Reynolds number, and aerodynamic efficiency is correspondingly reduced at altitude. In both conditions, efficiency peaks at a similar angle of attack, directly impacting glide range and endurance. These results underline the necessity of viscous CFD validation, particularly at stratospheric, low-Reynolds conditions, and constitute the aerodynamic database used for subsequent flight-performance and stability-and-control assessments.

The flight dynamics analysis, based on the CFD-derived stability derivatives, confirmed dynamically stable longitudinal modes at both altitudes, although with reduced damping at higher altitude. The lateral-directional modes remained largely satisfactory as well, with the exception of a mildly unstable spiral mode and a weakly damped Dutch roll mode at higher altitude, both considered manageable through active control.

This iterative OpenVSP--CFD loop drove several geometry revisions before convergence: the control surfaces were resized to achieve adequate control authority, and the dihedral and sweep angles were progressively refined, ultimately converging on the final configuration presented above.

\subsection{Configuration}

The aerodynamic geometry defined through the analyses presented in the previous section provided the reference for the development of the physical Space Dart prototype. The resulting configuration combines the final aerodynamic layout with a redesigned internal arrangement, a manufacturable structural subdivision and a material distribution aimed at limiting the total mass of the vehicle. Most of the avionics inherited from the preliminary prototype were retained, while their positions and the surrounding CAD geometry were modified to fit the available volume and improve system integration.

\subsubsection{Geometric Configuration}

The final aircraft maintains the tailless delta-wing layout introduced during the preliminary design, complemented by a single vertical stabilizer and three moving control surfaces: two elevons and one rudder. The configuration has a wingspan of approximately 0.688 m and a fuselage length of 0.345 m. The wing is characterized by a leading-edge sweep angle of 42.3$^{\circ}$, a trailing-edge sweep angle of 6$^{\circ}$ and a positive dihedral angle of 4$^{\circ}$. The latter represents a relevant feature of the final configuration, contributing to the required lateral stability of the aircraft. The vertical stabilizer has a height of 0.080 m, while the reduced dimensions of the rudder and elevons reflect the control-surface sizing obtained through the aerodynamic development described in Section 3.3.

\subsubsection{Avionics Configuration}

The onboard systems are arranged longitudinally according to their function, accessibility and contribution to the aircraft mass distribution. At the front of the vehicle, a CADDX ANT 1200TVL camera is installed at the nose with a slight downward inclination, providing a clearer view of the terrain during the glide. The 4S, 1300 mAh battery is positioned directly behind the camera, where its mass contributes to maintaining the required centre-of-gravity position. The video-transmission antenna is also enclosed within the lower forward portion of the fuselage, removing the need for an externally protruding installation.

The Pitot tube is integrated into the upper front fuselage and connected through short pressure lines to a Matek ASPD-4525 AirSpeed module. The latter is positioned above the flight control computer, while the video transmitter is accommodated below it. This arrangement is enabled by an elevated support for the Matek F411-WTE flight control computer, which remains close to the aircraft centre of gravity and acts as the computational core of the onboard system.

The navigation and command-and-telemetry devices are located farther aft. The GNSS board is positioned immediately behind the flight control computer, while the Matek ELRS-R24-D unit is installed below it. The GNSS antenna is placed toward the rear of the fuselage to increase its separation from the other electronic devices. The two ELRS antennas are contained within the airframe and oriented approximately 45$^{\circ}$ toward the front and outside of the aircraft. Together, the GNSS, ELRS, AirSpeed system and sensors integrated into the flight controller provide the information required for navigation, flight-state estimation, telemetry transmission and control-surface actuation.

The two elevons are actuated by 13 g metal-geared servos installed directly inside the inner wing sections. Their output arms protrude through small openings in the lower wing surfaces and are connected to the elevons through 1.5 mm steel rods. The rudder servo is positioned in the rear upper fuselage, close to the vertical stabilizer, and operates the rudder through a symmetric push-pull linkage. Flat nylon hinges are adopted for all three moving surfaces. The parachute and its dedicated actuation servo are not included in the present prototype, as the available internal volume was allocated to the systems required for manufacturing and initial flight testing.

\subsubsection{Structural Subdivision}

The final CAD model is divided into components according to the printer build volume, the required printing orientation and the accessibility of the onboard systems. The upper fuselage consists of front and rear sections, while the lower fuselage is divided into symmetric left and right sections and a separate rear component. The outer wings are separated from the central fuselage structure, leaving the wing-root regions and the elevon servos integrated into the lower fuselage. Each outer wing is further divided into a central section and a wing tip. This results in a modular configuration that provides direct access to the avionics and allows individual parts to be manufactured or replaced without reproducing the complete airframe.

\subsubsection{Manufacturing Configuration}

The prototype is manufactured through fused-deposition modelling using a Bambu Lab X1E printer, characterized by a build volume of 256 $\times$ 256 $\times$ 256 mm. Most of the fuselage and the rigid connecting components are produced using Basic PLA. The elevons and rudder are manufactured separately using coloured Basic PLA, improving their visibility during assembly and ground checks.

The wings are instead produced using Bambu Lab PLA Aero, a foaming material selected to reduce the mass of the lifting surfaces while preserving their external geometry. Each wing section adopts two wall loops and a 10\% gyroid infill, providing a compromise between mass, rigidity and print repeatability. The same two-wall, 10\% gyroid configuration is used for the moving control surfaces. Following printing, the components require only local post-processing, mainly consisting of support and brim removal, light sanding and preparation of the connection and hinge interfaces.

\subsubsection{Final Physical Properties}

The complete integrated CAD configuration has a predicted mass of approximately 0.720 kg, of which 0.502 kg is associated with the printed structure and approximately 0.219 kg with the avionics and represented assembly components. The longitudinal centre of gravity is located at $x_{\mathrm{CG}} = 138.84$ mm in the adopted CAD reference frame, whose origin is positioned 16 mm behind the fuselage tip. After manufacturing and complete integration, the prototype has a measured mass of approximately 0.740 kg. The difference of about 20 g is attributed mainly to wiring, magnets, adhesive and other small assembly elements not fully represented in the CAD model. The resulting vehicle remains below the 1 kg design limit and constitutes the physical configuration adopted for the first experimental activities.

\subsection{Way Forward}

The final configuration meets all static and dynamic stability requirements at sea level, but the analysis at 20,000 m highlighted two operative criticalities that define the near-term development priorities: a mildly unstable spiral mode and a poorly damped Dutch roll, together with a reduced control-surface effectiveness at altitude (rudder yawing-moment derivative and aileron side-force derivative both lower than at sea level). Other areas of potential criticality arise from the choice of the onboard equipment: specific hardware may be necessary to improve mission performance and increase reliability. These aspects can, in turn, have influences on the aircraft assembly strategy. Addressing these issues, together with consolidating the aerodynamic database and improving the onboard system, defines the following way-forward activities.

\subsubsection{Aerodynamic and Geometric Optimization}

Detailed refinements to the current geometry are foreseen to improve lateral-directional dynamic stability at 20,000 m and to further increase aerodynamic efficiency. Candidate modifications include the introduction of a ventral fin and of winglets, both aimed at enhancing directional stability and damping at stratospheric altitude without penalizing the sea-level performance already validated.

\subsubsection{Active Control Systems}

Since geometric optimization alone may not fully resolve the lateral-directional criticalities, the development of active control laws is planned, specifically targeting active damping of the Dutch roll mode and stabilization of the spiral mode at stratospheric altitude. These control laws could be implemented through the existing control surfaces or through additional dedicated ones.

\subsubsection{Further CFD Analysis Across the Altitude Range}

The current aerodynamic database was built at two discrete flight conditions (sea level and 20,000 m). Additional multi-altitude CFD simulations are planned to identify the altitude at which the lateral-directional dynamic instabilities first emerge, providing a more complete picture of the vehicle's behavior across the full descent profile.

\subsubsection{Experimental Validation}

Experimental verification is planned through both wind-tunnel testing and flight tests. Wind-tunnel campaigns will validate the CFD results and characterize the aerodynamic behavior under controlled conditions, while flight tests will allow direct comparison between the theoretical/numerical predictions and the actual in-flight behavior of the glider, including dedicated dynamic-stability test maneuvers.

\subsubsection{Free-Controls Stability Study}

Evaluating this scenario provides crucial insights into the vehicle's dynamic behavior when control surfaces lose authority, which simulates an on-board power failure or mechanical link damage. Consequently, ensuring both static and dynamic stability during free-control conditions is highly recommended to guarantee proper aircraft behavior and increase the chances of returning the aircraft to ground safely even in the occurrence of a major failure.

\subsubsection{Servo Actuator Sizing}

Following the re-specification of the glider's control surfaces, the servo actuators must be properly sized. This process primarily requires fulfilling the maximum torque demand while ensuring a rapid response time and high precision. These constraints are derived, respectively, from an accurate estimation of the elevon and rudder hinge moments, and from stability analyses concerning control surface deflection angles.

\subsubsection{Prototype Assembly Strategy}

A comprehensive study focusing on the reliability of the structural joints is required. This process entails a specific assessment of bond strength, which could potentially lead to a redesign of the interfacing connections and their associated bonding methodologies.

\subsubsection{Parachute Design}

This section addresses the final phase of the nominal flight. Based on the mechanical, aerodynamic, and inertial characteristics of the model, an appropriate parachute must be designed. This component must ensure a safe descent velocity to preserve structural integrity upon landing, alongside the implementation of a proper deployment procedure.

\subsubsection{Mission-Specific Equipment}

Along with what mentioned in the previous paragraphs, additional devices may be required by the mission the Space Dart is employed in. The key constraint on potential different equipment is the preservation of C.O.G. position.

\subsection{Model Predictive Control for Guidance and Control}

Model predictive control (MPC) and convex optimization provide a promising path for the next Space Dart control architecture. An MPC guidance layer can repeatedly compute feasible bank, heading, and flight-path commands from the aerodynamic model, estimated wind, remaining altitude and energy, actuator limits, terrain constraints, and the selected landing or game objective. The existing fast attitude-rate loops can remain responsible for inner-loop stabilization, while MPC operates at a slower rate to generate constraint-aware guidance references.

This approach is supported by predictive and convex-control methods developed for other safety-critical aerospace systems. Predictive control has been assessed for CubeSat detumbling under time-varying magnetic torque authority \cite{iskender2026b}; robust tube MPC has been developed for constraint-satisfying rendezvous on elliptical orbits \cite{ISKENDER2026}; that tube framework has been augmented with coupled propellant-slosh dynamics and partial robustness guarantees for proximity operations \cite{iskender2026slosh}; and convex pursuit--evasion games have been formulated for spacecraft proximity operations on circular and elliptical orbits \cite{iskender2026convex}. Although Space Dart is an atmospheric glider rather than a spacecraft, each case addresses constrained decision-making under model uncertainty and disturbances. In addition, MPC for rendezvous and docking with uncooperative targets has been experimentally verified in prior doctoral work \cite{burak2020model}, supporting the practical promise of the approach. The Space Dart simulator provides an appropriate environment to validate the controller over varied launch locations, wind profiles, and mission objectives before flight deployment.

\section{Space Dart Simulator}

The Space Dart Simulator is the demonstration of the Space Dart ambitions. It runs in any modern browser, against real terrain from space, and places the user at 20 kilometres altitude with the world beneath them and a glider to fly home.

Launch sets the user at 20 kilometres and the world below is not a game map, it's the World we live in, it is the same data used in professional geospatial applications, rendered from Cesium World Terrain and satellite imagery. Twelve launch sites are available: Antalya over the Taurus Mountains in Turkey, seat of the current IAC congress, Torino above the Po Valley and Alps, site of Thales Alenia Space developing the glider, Grand Canyon in the US, Bali with Mount Agung on the horizon in Indonesia, the Dolomites in Italy, Santorini's caldera in Greece, Mount Fuji in Japan, the Saharan dunes between Morocco and Algeria, Queenstown above the Remarkables in New Zealand, Patagonian glaciers at the border of Argentina and Chile, Cappadocia in Turkey, and the Norwegian Fjords.

From there altitude is the only fuel, and it is spent constantly. The user must manage energy through the flight, diving accelerates, climbing costs speed and range.

\subsection{Modes of Use}

Three modes shape the experience differently.

\subsubsection{Gate Game}

The demonstration of the glider's main purpose, to serve as a physical element in an Augmented Reality game. Coloured rings appear in the sky ahead of the player, rendered against real terrain at altitudes that follow the landscape beneath them; different rings have different scores, with a score multiplier that grows with consecutive hits. A countdown timer is visible for each gate; missing it moves the chain forward. The key mechanic is that both the current gate and the next one are always visible simultaneously, letting the user decide which to target, teaching energy management. As the flight descends below 3,000 metres above the terrain, the gate sequence ends and a finishing ring appears, far from the ground to avoid unfortunate analogies. The final score depends on how precisely the user flies through it. The entire sequence (gate placement, chain propagation, finish line) is adaptive, pulling the flight toward the landing zone as altitude runs out, and if the pilot loses control and recovers far from the planned track, the system detects the deviation and rebuilds the gate chain from the pilot's actual position rather than leaving them locked out of the game.

\begin{figure}[t]
\centering
\includegraphics[width=\linewidth]{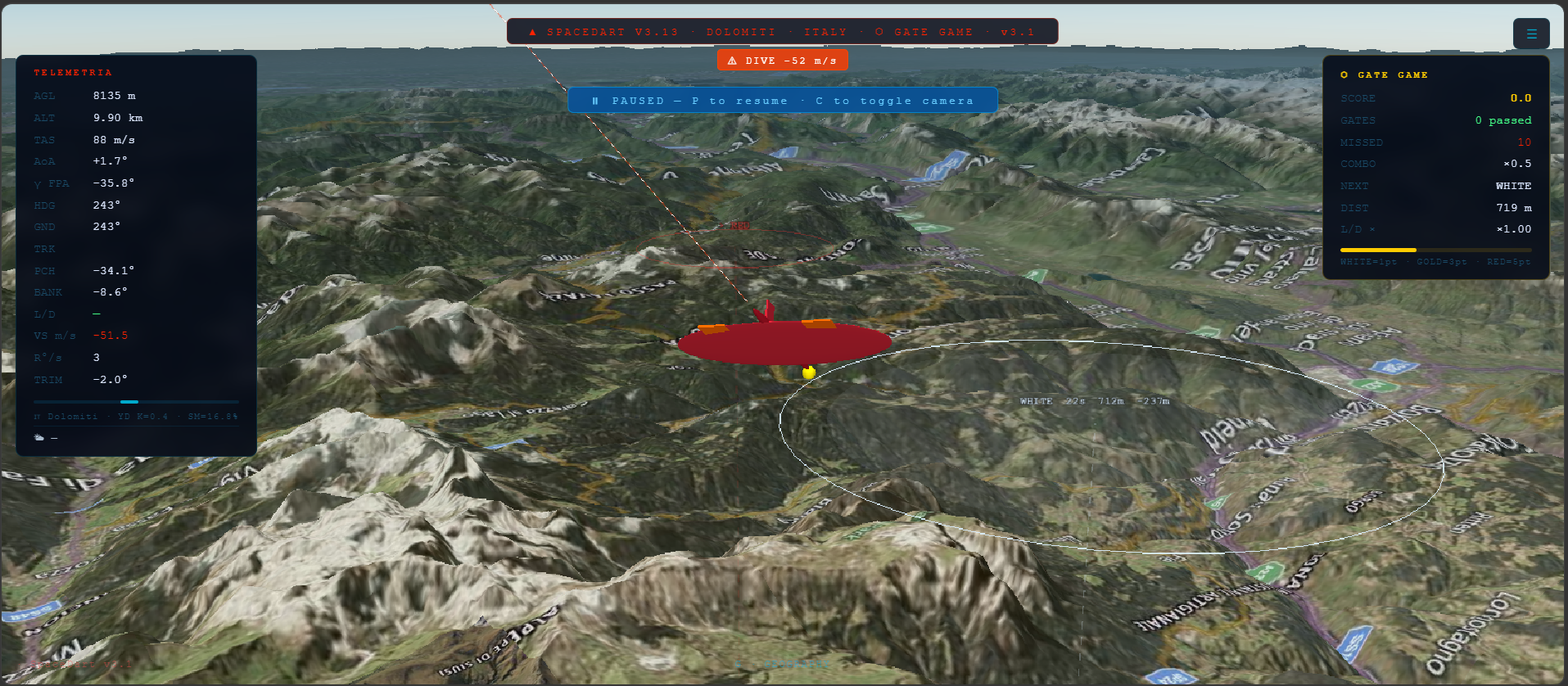}
\caption{Gate Game in flight over the Dolomites location: two gates are visible simultaneously, with the HUD, score, timer, and terrain below.}
\label{fig:gate-game}
\end{figure}

\subsubsection{Education Mode}

Seven flight dynamics demonstrations run in sequence, each with a plain-language explanation, a forced excitation of the relevant mode, and a success criterion the user must satisfy to advance. The sequence covers: short period, phugoid, Dutch Roll, spiral divergence, coordinated banked turn, roll subsidence, and stall recovery. Each mode follows the same structure: an introduction card explains what is about to happen and why it matters; the simulator then excites the mode automatically (a pitch pulse for the phugoid, a rudder kick for Dutch Roll, an aileron deflection for spiral) while the user observes; a goal is set; and a feedback card closes the loop with a pass or fail judgement and a brief physical explanation of what the user saw.

The onboard flight control system is visible and active throughout: users see how the yaw damper suppresses Dutch Roll, how the attitude hold catches the bank angle at the moment they release the controls, how spiral divergence develops slowly enough that early action is easy but late action is nearly impossible. The mode is designed to be used without any prior knowledge of aeronautics, but to leave the user with a genuine mental model of why the vehicle behaves as it does.

\begin{figure*}[t]
\centering
\includegraphics[width=.49\textwidth]{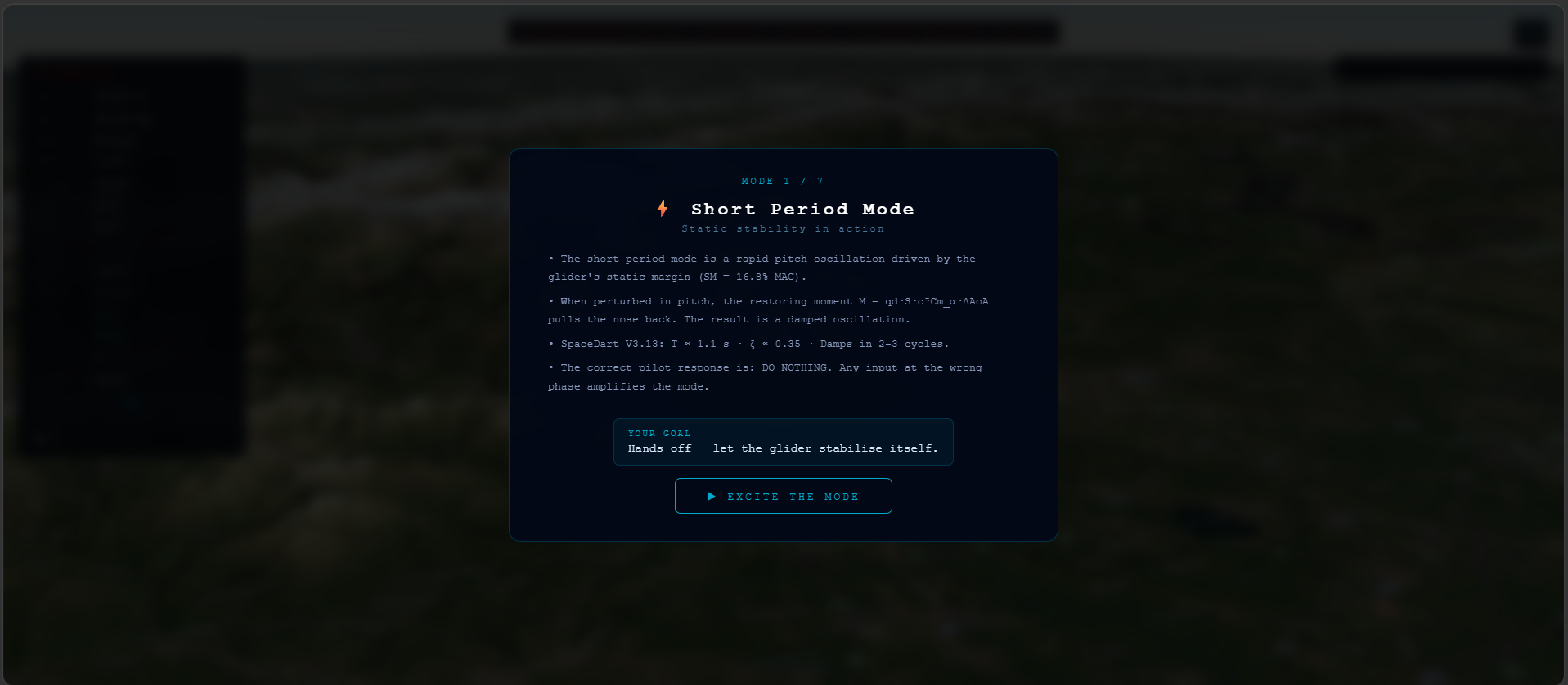}\hfill
\includegraphics[width=.49\textwidth]{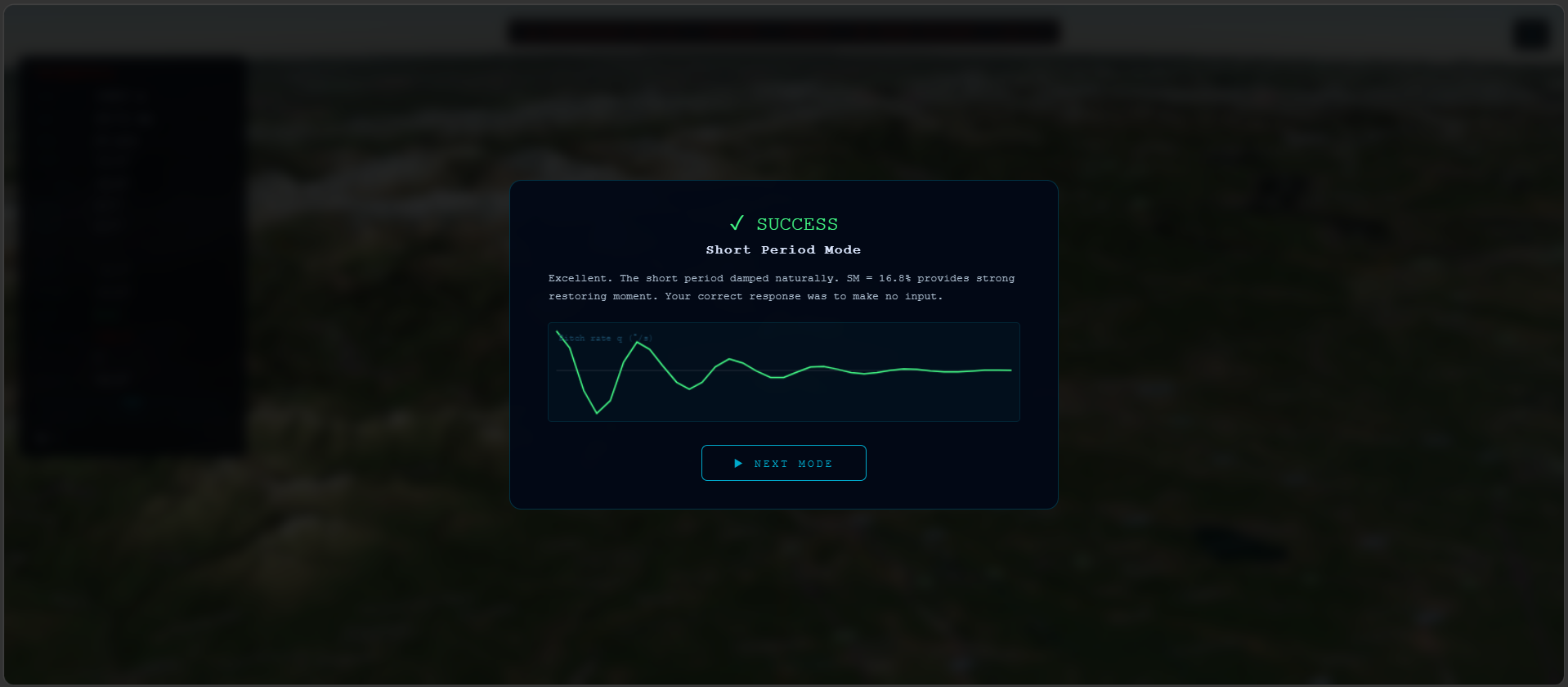}
\caption{Education Mode: Dutch-roll excitation card with explanatory text and flight-control-system gain display.}
\label{fig:education-mode}
\end{figure*}

\subsubsection{Free Flight}

The user flies where they want, for as long as they can, with full access to telemetry, weather data, and the geographic overlay. This mode supports both casual exploration and technical use: the debug panel exports a 29-variable time series at 1 Hz, suitable for offline analysis or as training data for machine-learning autopilot development.

A geographic overlay the user can activate and deactivate complete the free flight. This feature populates the screen with points of interest visible from the current position and altitude. Flying over the Norwegian Fjords, the user receives information on the geology of the Geiranger, the ecology of the waterfalls, and the history of Viking settlement. Over Cappadocia, the fairy chimneys and the UNESCO heritage context appear as the caldera comes into view. The database covers 172 entries across the twelve locations, drawing from natural history, archaeology, industry, and local culture.

\begin{figure}[t]
\centering
\includegraphics[width=\linewidth]{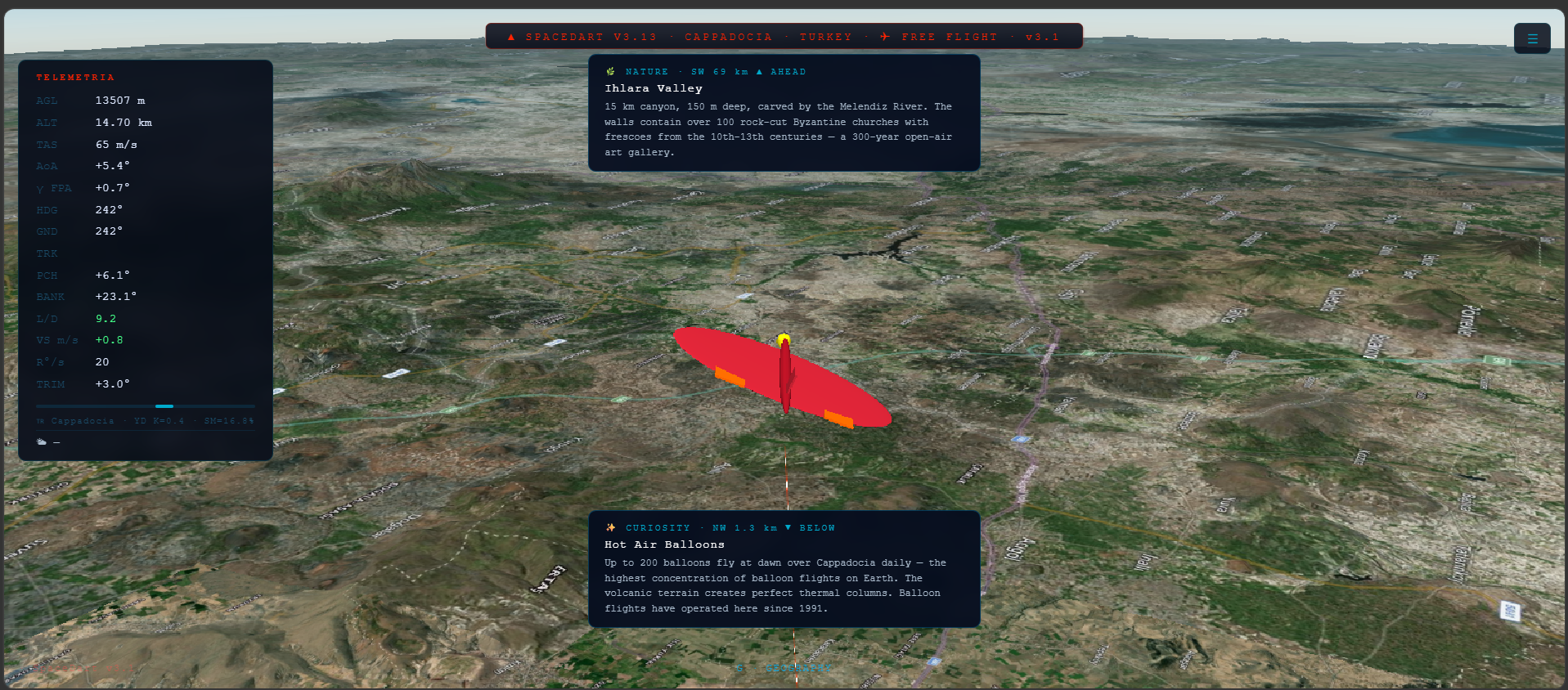}
\caption{Geographic overlay active over Cappadocia: forward-cone projection and points-of-interest cards beside flight telemetry.}
\label{fig:geographic-overlay}
\end{figure}

\subsection{System Architecture}

The simulator is conceived as a single-page web application requiring no installation beyond a Python 3 HTTP server and a modern browser. CesiumJS 1.114 provides real terrain and satellite imagery; all physics are computed in a self-contained JavaScript module with no rendering dependencies, enabling future reuse in server-side or embedded contexts.

The physics runs at approximately 60 Hz on the Cesium scene update event. A real-time weather layer fetches wind profiles and thermal activity from Open-Meteo at launch, integrating surface and stratospheric wind components into the trajectory integration. The audio engine generates wind noise whose frequency and intensity scale physically with airspeed and air density, quieter and higher-pitched in the thin stratospheric air, louder and fuller at low altitude. These complete spatial and physical grounding that makes the experience feel real rather than game-like.

\subsection{Aerodynamic Fidelity and Control Law Validation}

The physics model is based on the CFD analyses and the calculated lift, drag, and pitching moment coefficients, adapting continuously as altitude and airspeed change, using the instantaneous Reynolds number computed from ISA atmosphere \cite{iso2533} and Sutherland viscosity \cite{sutherland1893}. Ten lateral-directional and five longitudinal stability derivatives complete the aerodynamic model, providing the coupling between roll, yaw, and sideslip that drives the flight dynamic behaviour.

The flight control system mirrors the four-loop architecture of the iNav firmware running on the physical vehicle's Matek flight controller: a yaw rate damper, a sideslip damper active below 10 km, a roll rate damper, and an attitude hold that captures the bank angle at the instant of pilot input release. Before settling on the final control parameters, a structured parametric study was conducted over a grid of aileron authority and roll damping gain values, simulating both realistic brief inputs and worst-case sustained commands at the flight condition identified as most critical from telemetry data. The simulator utilisation required to tune aileron authority to achieve intended "bank-and-pull" handling quality without introducing instabilities under realistic inputs. This result directly informed the initial parameter selection for the physical flight controller, providing a quantitative starting point for the first drop tests.

Flight termination conditions are terrain-aware: the simulator continuously queries real terrain elevation beneath the glider via the Cesium globe API, ending the flight on ground contact rather than at a fixed altitude floor. A torsion-based structural failure criterion, derived from a first-order Bredt-Batho analysis of the wing's D-box section \cite{megson2017}, is preferred over a simple velocity threshold, reflecting the fact that the wing's torsional load at a given speed varies by more than an order of magnitude between sea level and 20 km altitude.

\subsection{Towards Deployment at Scale}

The simulator is, today, a standalone demonstration running on a single machine. The gate game's scoring, chain mechanics, and finish line are all built to support a scaling scenario of educational games, serious-games and competitive events. The geographic overlay and education content are already structured as a broadcast experience: information appears contextually as the flight passes over points of interest, without requiring user interaction, making the content accessible to spectators as well as pilots.

What remains to be built is the infrastructure layer: real-time telemetry ingestion from the physical vehicle, the crowd input aggregation system, and the streaming pipeline. The simulator provides the rendered world and the physics engine. Everything else is integration.

\section{Use Cases}

The Space Dart is a vehicle at the intersection of several disciplines and markets. Its defining characteristics open a range of applications that do not map neatly onto existing categories. The following sections outline the principal use cases identified during the SpArks intrapreneurship project.

\subsection{Events}

Space Dart's main purpose is to act as an event platform where each flight is physically unique and non-reproducible. A real balloon-and-glider event has a launch window, a weather dependency, a recovery operation, and a single outcome. These properties are the conditions that make competition meaningful and spectacle possible.

The event format envisioned is inspired by FPV drone racing or eSports: multiple teams compete simultaneously, each piloting a Space Dart released from the same altitude over the same terrain, racing to accumulate the highest gate score or to land closest to a target designated in the virtual overlay. The competition is resolved in real time, streamed globally, and decided by a combination of aeronautical skill, energy management, and tactical choice. The rules are simple enough to be understood by a spectator with no aeronautical background; the underlying physics are complex enough that expertise produces a measurable advantage.

A dedicated sub-category with long-term significance is inter-university competition. Each participating institution designs, builds, and operates its own vehicle, constrained to the Space Dart class definition but free to optimize within bounds. The competitive event provides the public incentive structure; the aeronautical research it drives is a direct consequence. This format has precedent in Formula SAE, CubeSat competitions, and rocketry leagues, but the Space Dart's combination of stratospheric reach, unpowered return, and real-terrain AR overlay gives it a spectator appeal that bench-built satellite hardware cannot match.

All of this presupposes a class of pilots who do not yet exist. Flying a stratospheric glider from release to precision landing is a learnable skill, but not a trivial one; the pool of people who can do it well will be small, and like all elite physical skills it will attract a far larger audience than it has practitioners. The relationship between pilot and spectator is where the simulator closes the loop: every viewer can open a browser, select the same location, and attempt the same flight the competition pilot just flew. The experience is not identical, but the physics are the same, and the skill gap between watching and doing narrows.

\subsection{Training}

The Space Dart occupies a position in the training landscape that does not currently exist: a low-cost, physically consequential glider platform operating at different altitudes up to the stratosphere. A pilot training on a full flight simulator learns procedures and develops skills, but does so without the irreversible stakes that sharpen judgement in real operations, the knowledge that a wrong decision destroys the vehicle and ends the mission. The Space Dart reintroduces those stakes at a cost and safety profile compatible with repeated use: the vehicle is inexpensive, the flight is unmanned, and the recovery zone is chosen to eliminate risk to third parties. This makes the Space Dart a practical bridge between the fully virtual and the fully physical. For glider pilot training, it provides a platform for practising energy management, approach geometry, and cross-wind correction under real atmospheric conditions, with feedback that is physical rather than simulated. For operator training in unmanned systems more broadly, it provides a vehicle whose flight dynamics are well characterised, whose onboard FCS can be configured for varying levels of autonomy, and whose cost per flight is low enough to permit the repetition that skill acquisition requires.

\subsection{Military Applications}

Stratospheric gliders of the Space Dart class are of interest for defence and security applications in several distinct roles.

In combination with stratospheric balloons, the Space Dart can perform wide-area observation over regions of interest (borders, maritime approaches, or remote terrain) and return its sensor payload to a designated recovery zone. The unpowered return profile, with no RF emissions during descent, reduces the vehicle's detectability. The low unit cost and the absence of an onboard crew make the risk profile acceptable for operations over contested or difficult terrain.

\subsection{Civil Applications}

The stratospheric column through which the Space Dart descends is one of the least sampled volumes of the atmosphere making meteorological and climatological sampling the most immediate application: wind shear characterisation, humidity profiling, and aerosol measurement at altitudes between 5 and 20 km, with the instrument package returned to base intact for reuse. The glider becomes a mobile atmospheric sounding platform with a fundamentally different sampling geometry from radiosondes: it moves horizontally through the atmospheric column rather than vertically, enabling horizontal gradient measurement at fixed altitude bands. Environmental monitoring is a related application: the glider's altitude and range make it suitable for atmospheric pollution plume tracking, volcanic ash monitoring, and wildfire smoke column characterisation over areas too large or dangerous for low-altitude UAV coverage.

Tropospheric GNSS profiling is a well-matched secondary application. The dominant source of ranging error in ground-based GNSS receivers is neutral atmospheric refraction in the troposphere and tropopause, driven by pressure, temperature, and humidity gradients \cite{saastamoinen1972}. A glider descending from 20 km samples data to feed GNSS signal propagation correction models. The application becomes more valuable as release altitude increases; flights originating above 25--30 km would sample the full depth of the tropospheric delay profile.

In all scientific applications, the vehicle's FCS and the established flight dynamics model ensure that the trajectory can be planned and predicted before launch, allowing instrument exposure times and sampling altitudes to be specified in advance.

Both the simulator and the real flight opportunity are a mine of data generation capability that accrues naturally with simulator use. Every simulator session produces a time series of 29 state and aerodynamic variables at 1 Hz: position, attitude, velocity, control surface deflections, Reynolds number, load factor, and aerodynamic coefficients throughout the flight. This dataset grows without additional cost per session and is physically consistent as generated by the same six-degree-of-freedom model and CFD-derived aerodynamic data that contributes to the dataset at every real flight.

For autonomous glider guidance development, this represents a high-quality source of training data. The flight envelope of the Space Dart presents challenges for autopilot design that are not well represented in existing UAV datasets. The simulator, used at scale across many sessions and launch locations, generates diverse trajectories through this envelope under varied weather conditions and piloting styles. The simulator does not implement autonomous control; it provides the data from which autonomous control could be learned.

\section{Conclusions}

The Space Dart project demonstrates that a stratospheric glider can serve simultaneously as a research platform, an engineering testbed, and a public-facing experience, three roles that are rarely combined in a single vehicle. The three Master theses presented in this paper trace a complete development cycle: from the definition of baseline requirements, avionic architecture and preliminary aircraft configuration, through the aerodynamic characterization and stability validation via the combined OpenVSP--CFD methodology, to the physical realization of the airframe and its first experimental flight campaigns. Together, these efforts have produced a flight-ready configuration whose aerodynamic behaviour, stability characteristics, and control-surface sizing are grounded in high-fidelity simulation and confirmed, where possible, by test data.

The initial section of this study focused on investigating the requirements governing the design, providing a detailed analysis of the constraints and performance standards to which the glider is subjected. Specifically, the analysis addressed regulatory, environmental and mission requirements. Downstream of this, the design of the on-board avionics architecture has been performed. Different system configurations were assessed to identify the optimal layout; following this selection, the necessary devices were itemized. Consequently, a specific set of commercial components was defined to meet the list of required devices to satisfy the imposed requirements.

The work has also surfaced the criticalities that naturally emerge when a design is pushed from paper to prototype: the mildly unstable spiral mode and weakly damped Dutch roll observed at stratospheric altitude, the reduced control effectiveness in thin air, and the practical challenges of manufacturing, integration and launch logistics encountered during the flight-test campaigns. None of these are disqualifying; all are addressed in the way-forward activities outlined above, spanning aerodynamic refinement, active control law development, further multi-altitude CFD analysis, and dedicated wind-tunnel and flight testing.

Beyond the vehicle itself, the Space Dart Simulator shows that the same aerodynamic database and flight control architecture developed for the physical glider can be repurposed into an accessible, real-terrain digital experience, one capable of teaching flight dynamics, generating usable training data for autonomous guidance research, and, most importantly, closing the gap between the small population of qualified pilots and the much larger public that can now fly the same physics from a browser. This is the core thesis of the SpArks initiative: that participation, not observation, is the natural next step in public engagement with space.

Taken together, the technical results and the outreach framework converge on the same conclusion. Space Dart is not only a viable stratospheric glider from an aerodynamic and flight-dynamics standpoint, but a credible foundation for a new category of space-adjacent activity, spanning competitive events, pilot and operator training, defence and civil sensing applications, and scientific data collection in an undersampled region of the atmosphere. The lessons learned across design, simulation, manufacturing and testing define a clear and achievable path toward the next milestone: a fully instrumented, actively controlled Space Dart flying end-to-end from balloon release to precision landing, with the simulator running in parallel as its public window.
\bibliography{Space_Dart_IAC2026}
\end{document}